\documentclass[
reprint,
twocolumn,
superscriptaddress,
nofootinbib,
aps,
prl,
nobalancelastpage,
10pt
]{revtex4-2}
\usepackage[T1]{fontenc}
\usepackage{newtxtext}
\usepackage{array}
\usepackage{amsmath}
\usepackage{amssymb}
\usepackage{bm}
\usepackage{mathtools}
\usepackage{bbm}
\usepackage{physics}
\usepackage{graphicx}
\usepackage{here}
\usepackage{dcolumn}
\usepackage{makecell}
\usepackage{hyperref}
\usepackage{xcolor}
\usepackage{ascmac}
\usepackage{appendix}

\hypersetup{
setpagesize=false,
bookmarksnumbered=true,
bookmarksopen=true,
colorlinks=true,
linkcolor=blue,
citecolor=blue,
urlcolor=magenta,
}

\begin{document}

\preprint{APS/123-QED}

\title{Topological Decomposition of Entropy Production}

\author{Kaito Tojo}
\email{
    tojo@noneq.t.u-tokyo.ac.jp
}
\affiliation{
    Department of Applied Physics, The University of Tokyo, 7-3-1 Hongo, Bunkyo-ku, Tokyo 113-8656, Japan
}

\author{Shoki Sugimoto}
\affiliation{
    Department of Applied Physics, The University of Tokyo, 7-3-1 Hongo, Bunkyo-ku, Tokyo 113-8656, Japan
}
\affiliation{
    Nonequilibrium Quantum Statistical Mechanics RIKEN Hakubi Research Team, RIKEN Pioneering Research Institute (PRI), Wako, Saitama 351-0198, Japan
}

\author{Rihito Nagase}
\affiliation{
    Department of Applied Physics, The University of Tokyo, 7-3-1 Hongo, Bunkyo-ku, Tokyo 113-8656, Japan
}

\author{Shintaro Ae}
\affiliation{
    Physical and Theoretical Chemistry Laboratory, University of Oxford, South Parks Road, Oxford OX1 3QZ, United Kingdom
}

\author{Takahiro Sagawa}
\affiliation{
    Department of Applied Physics, The University of Tokyo, 7-3-1 Hongo, Bunkyo-ku, Tokyo 113-8656, Japan
}
\affiliation{
    Quantum-Phase Electronics Center (QPEC), The University of Tokyo, 7-3-1 Hongo, Bunkyo-ku, Tokyo 113-8656, Japan
}
\affiliation{
    Inamori Research Institute for Science (InaRIS), Kyoto-shi, Kyoto 600-8411, Japan
}


\begin{abstract}
    Entropy production splits into excess and housekeeping parts, reflecting the breaking of detailed balance.
    For overdamped Langevin systems on closed Riemannian manifolds, we show that the housekeeping entropy production further splits into two orthogonal parts,
    thereby specifying the topological contribution.
    The topological entropy production stems from circulation along a noncontractible cycle, with as many independent components as the first Betti number.
    Our decomposition refines the thermodynamic uncertainty relation into a joint constraint on the excess, rotational, and topological parts.
    This inequality provides a way to estimate the topological dissipation from trajectory data in steady states.
\end{abstract}

\maketitle
\textit{Introduction.---}
\begin{figure*}
    \centering
    \includegraphics[width=0.9\linewidth]{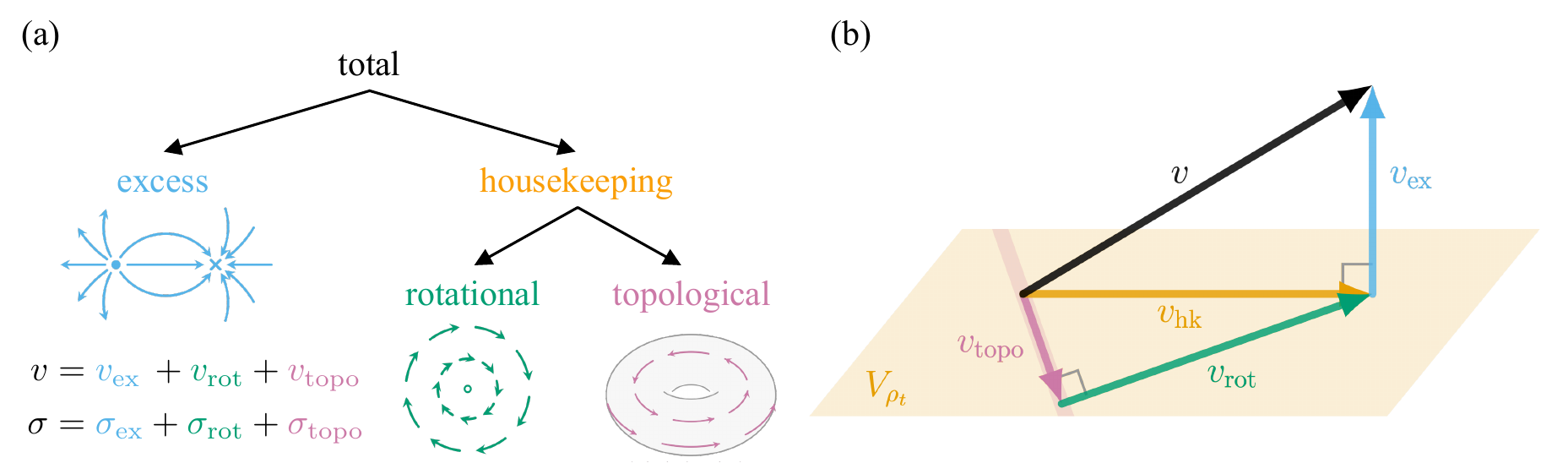}
    \caption{Schematic illustration of the topological decomposition.
    (a) The mean local velocity $v$ and the EPR $\sigma$ are first decomposed into excess and housekeeping parts.
    The housekeeping part is further decomposed into rotational and topological parts.
    The excess velocity fields are gradient fields, the rotational velocity fields are curl fields, and the topological velocity fields are curl-free but not gradient fields, characterizing the global circulation.
    (b) The housekeeping mean local velocity is given by the orthogonal projection of the total velocity onto $V_{\rho_t}$.
    The housekeeping mean local velocity is further orthogonally decomposed.
    }
    \label{fig:Schematic}
\end{figure*}
Identifying the sources of dissipation is a central problem in nonequilibrium physics.
In stochastic thermodynamics~\cite{Sekimoto_book_2010, Seifert2012-wr}, this is often done by splitting the entropy production into parts with distinct physical origins~\cite{Schnakenberg1976-qu, Esposito2012-os, Horowitz2014-jo, Lynn2022-we, Sekizawa2024-mw}.
A prototypical example is the housekeeping--excess decomposition~\cite{Oono1998-rw, Hatano2001-me, Speck2005-nw, Esposito2007-kq, Komatsu2008-jn, Esposito2010-so, Esposito2010-ns, Van-den-Broeck2010-og, Sagawa2011-wc, Maes2014-qx, Kobayashi2022-lc, Yoshimura2023-zh, Yoshimura2024-lq, Nagayama2025-ew, Kolchinsky2026-ai, Sireci2026-wp}.
In the Maes--Neto\v{c}n\'{y} decomposition for overdamped Langevin systems~\cite{Maes2014-qx}, the excess entropy production is identified as the minimum dissipation needed to transform the state,
and the housekeeping entropy production is the rest, produced by nonequilibrium flows that leave the state unchanged.
The corresponding two parts of the mean local velocity are orthogonal in a natural inner product, providing a clear geometric interpretation~\cite{Dechant2022-al, Dechant2022-tr, Nagase2026-bn}.
In Euclidean space, the housekeeping probability current can be written as the curl of a vector potential~\cite{Nakazato2021-lj}, so the housekeeping entropy production comes entirely from rotational flow.

Some systems, however, require settings beyond Euclidean space~\cite{Nakahara_book_2003}, in their local or global geometry~\cite{Reister-Gottfried2007-hl, Naji2007-rl, Quemeneur2014-hq}.
For such systems, Langevin dynamics and stochastic thermodynamics have been formulated on Riemannian manifolds~\cite{Graham1977-ro, van-Kampen1986-kv, Polettini2013-gj, Birrell2017-rs, Ding2020-xl, Ding2022-ut, Diosi2024-se, Nakamura2024-ru, Nemeth2025-jj, Miller2025-hl, Nagase2026-px}.
On general manifolds, the global topology can be nontrivial: the state space can contain noncontractible cycles, i.e., loops that cannot be continuously shrunk to a point.
Such cycles arise when some coordinates can be periodic, as for the rotation angles of coupled rotary motors such as F$_\mathrm{o}$F$_1$-ATP synthase~\cite{Lathouwers2020-qp} and for driven systems under periodic boundary conditions.
Another case is when the state space can have holes, as for colloids moving around defects~\cite{Mahault2022-cc}.
In previous studies, topological contributions to the entropy production have been discussed for the steady state~\cite{Qian1999-se, O-Byrne2024-cf}, and topology has also been studied in other aspects of stochastic thermodynamics~\cite{Chernyak2009-uu, Mahault2022-cc}.
However, a decomposition that systematically separates topological dissipation from local circulation beyond the steady state,
within the framework of the housekeeping--excess decomposition, has been lacking.

Here, we resolve this problem for overdamped Langevin systems on closed Riemannian manifolds, using the Maes--Neto\v{c}n\'{y} decomposition.
We choose this decomposition because it is directly related to the dynamics.
We show that the housekeeping entropy production rate (EPR) splits into two nonnegative parts, which we call rotational and topological (Fig.~\ref{fig:Schematic}).
We refer to the resulting decomposition as the topological decomposition; it is called the excess--rotational--topological decomposition in the accompanying paper~\cite{accompanying_paper}.
The topological part is curl-free and circulates along some noncontractible cycle.
Although the magnitude of the topological EPR is not a topological invariant,
the number of its independent components is given by the first Betti number $b_1$.
Our mathematical basis is the weighted Hodge decomposition~\cite{Witten1982-cy, Warner_book_1983, Bueler1999-zc} with the probability density as the weight.

The decomposition refines the thermodynamic uncertainty relation (TUR)~\cite{Barato2015-ub, Gingrich2016-zd, Horowitz2020-jz}, a lower bound on the entropy production in terms of current statistics, which has been used to estimate the entropy production from trajectory data~\cite{Gingrich2017-ly, Li2019-sx, Manikandan2020-sk, Van-Vu2020-yn, Otsubo2020-fb, Otsubo2022-yv, Das2026-ff}.
Extending the projective TUR~\cite{Kamijima2023-ty}, we bound each of the excess, rotational, and topological EPRs in a single inequality.
In the steady state, the mean and variance of any current along a curl-free field, such as the accumulated rotation angle of a rotary motor, give a lower bound on the topological EPR.
Optimizing over such fields makes the bound tight, providing a way to estimate the topological dissipation from measured currents.
Our results thus single out the dissipation caused by the state-space topology and show that it can be bounded from measured currents.

\textit{Setup.---}
We consider an overdamped Langevin system on a $d$-dimensional closed manifold $M$, i.e., a compact manifold without boundary.
We denote the position of the system by $x \in M$, with local coordinates $x^{\mu}$, and employ the Einstein summation convention.
The dynamics is specified by a possibly time-dependent force $F_{\mu}$, a mobility tensor $K^{\mu \nu}$, and a symmetric positive-definite diffusion tensor $D^{\mu \nu}$.

The inverse diffusion tensor $(D^{-1})_{\mu \nu}$ defines a Riemannian metric on $M$~\cite{Graham1977-ro, Polettini2013-gj, Diosi2024-se, Nakamura2024-ru},
which is the natural one for quantifying dissipation (see Eq.~\eqref{eq:EPR}).
Let $\nabla_{\mu}$ be the associated covariant derivative, and let $\mathrm{dvol}_{D^{-1}} \coloneq \sqrt{\abs{D^{-1}}}\, \prod_{\mu} \dd x^{\mu}$ be the associated volume element, with $\abs{D^{-1}} \coloneq \det[(D^{-1})_{\mu \nu}]$.
Settings with a different metric reduce to this one through a redefinition of the probability density and the drift (see the accompanying paper~\cite{accompanying_paper}).
The probability density $\rho_t > 0$ with respect to $\mathrm{dvol}_{D^{-1}}$ obeys the Fokker--Planck equation
\begin{equation}
    \partial_t \rho_t = - \nabla_{\mu} (v^{\mu} \rho_t),\quad v^{\mu} = K^{\mu \nu} F_{\nu} - D^{\mu \nu} \nabla_{\nu} \ln \rho_t,
    \label{eq:Fokker--Planck}
\end{equation}
where $v^{\mu}$ is the mean local velocity.

When the heat baths satisfy the local detailed balance condition~\cite{Esposito2010-ns, Van-den-Broeck2010-og}, the entropy production rate (EPR) is given by~\cite{Miller2025-hl}
\begin{equation}
    \sigma = \int_M v^{\mu} (D^{-1})_{\mu \nu} v^{\nu} \rho_t\, \mathrm{dvol}_{D^{-1}},
    \label{eq:EPR}
\end{equation}
which can be identified with the rate of thermodynamic entropy production, in units of the Boltzmann constant $k_{\mathrm{B}}$.
The key structure for what follows is that the EPR can be written as a squared norm, $\sigma = \|v\|_{\rho_t}^2$, with respect to the inner product
\begin{equation}
    \langle u, w\rangle_{\rho_t} \coloneq \int_{M} u^{\mu} (D^{-1})_{\mu \nu} w^{\nu} \rho_t\, \mathrm{dvol}_{D^{-1}}.
    \label{eq:inner_product}
\end{equation}
Any decomposition of $v$ into mutually orthogonal parts under Eq.~\eqref{eq:inner_product} therefore yields a decomposition of the EPR into nonnegative contributions.

\textit{Housekeeping--excess decomposition of the EPR.---}
The housekeeping--excess decomposition splits the mean local velocity $v$ into two orthogonal parts, so that the EPR splits into two nonnegative terms~\cite{Dechant2022-al, Dechant2022-tr, Nagase2026-bn}.
In this Letter, we focus on the Maes--Neto\v{c}n\'{y} decomposition~\cite{Maes2014-qx}, in which the excess velocity drives the time evolution of $\rho_t$ and the housekeeping velocity leaves $\rho_t$ invariant.
Other decompositions, including the Hatano--Sasa decomposition~\cite{Hatano2001-me}, and extensions to nonclosed manifolds are treated in the accompanying paper~\cite{accompanying_paper}.

To obtain the Maes--Neto\v{c}n\'{y} decomposition, we consider the space of velocity fields that leave $\rho_t$ unchanged, given by $V_{\rho_t} \coloneq \{ u \mid \nabla_\mu(u^\mu \rho_t)=0 \}$.
Then, the housekeeping velocity $v_{\mathrm{hk}}$ is obtained as the orthogonal projection of $v$ onto $V_{\rho_t}$ with respect to the inner product~\eqref{eq:inner_product},
and the excess velocity as the remainder, $v_{\mathrm{ex}} \coloneq v - v_{\mathrm{hk}}$ (see Fig.~\ref{fig:Schematic}(b)).
Integration by parts shows that a velocity field belongs to $V_{\rho_t}$ if and only if it is orthogonal to all gradient fields $D^{\mu\nu}\partial_\nu\phi$, so the excess velocity is itself a gradient field (see End Matter).
We thus have
\begin{equation}
    v^\mu = v_{\mathrm{ex}}^\mu + v_{\mathrm{hk}}^\mu,\quad
    v_{\mathrm{ex}}^\mu = D^{\mu\nu}\partial_\nu \alpha,\quad
    \nabla_\mu(v_{\mathrm{hk}}^\mu \rho_t) = 0,
    \label{eq:MN_decomposition}
\end{equation}
where $\alpha$ is a scalar function on $M$.
The housekeeping EPR then admits the following variational expression~\cite{Dechant2022-tr}:
\begin{equation}
     \sigma_{\mathrm{hk}} \coloneq \|v_{\mathrm{hk}}\|_{\rho_t}^2 = \max_{\substack{u \in V_{\rho_t},\ \|u\|_{\rho_t} = 1}} \langle u, v \rangle_{\rho_t}^2.
     \label{eq:housekeeping_EPR_variational}
\end{equation}
The diffusion term of the mean local velocity in Eq.~\eqref{eq:Fokker--Planck} is a gradient field, so it belongs to the excess part.
A nonzero housekeeping velocity thus requires nonconservative forces or breakdown of the fluctuation--dissipation relation $D^{\mu \nu} = k_{\mathrm{B}} T K^{\mu \nu}$.

This decomposition has two consequences.
First, only the excess velocity contributes to the state change, $\partial_t\rho_t = -\nabla_\mu(v_{\mathrm{ex}}^\mu \rho_t)$.
Second, since $v_{\mathrm{ex}}$ and $v_{\mathrm{hk}}$ are orthogonal, the EPR decomposes as
\begin{equation}
    \sigma = \sigma_{\mathrm{ex}} + \sigma_{\mathrm{hk}},
    \label{eq:excess_housekeeping_EPR}
\end{equation}
where $\sigma_{\mathrm{ex}} \coloneq \|v_{\mathrm{ex}}\|_{\rho_t}^2$.
The excess EPR is the minimum dissipation required to realize the given state change $\partial_t\rho_t$, which underlies its relation to optimal transport~\cite{Aurell2012-ua, Nakazato2021-lj, Dechant2022-tr}.
The housekeeping EPR is the remaining dissipation, produced by flows that do not change the state.
In the steady state, $v_{\mathrm{ex}}=0$ and hence $\sigma = \sigma_{\mathrm{hk}}$.

\textit{Topological decomposition of the EPR.---}
Our main result is that the housekeeping part further splits into two orthogonal parts: a rotational part and a topological part.
Consequently, the EPR consists of three nonnegative terms (see Eq.~\eqref{eq:closed_topological_EPR_decomposition}).
The topological contribution can be nonzero only if $M$ is topologically nontrivial in the sense that its first Betti number is nonzero.

We first explain the origin of the decomposition with a simple example.
In three-dimensional Euclidean space, the Helmholtz decomposition states that $\nabla \cdot (\bm{v}_{\mathrm{hk}} \rho_t) = 0$ implies that there exists a vector potential $\bm{A}$ such that $\rho_t \bm{v}_{\mathrm{hk}} = \nabla\times\bm{A}$~\cite{Nakazato2021-lj}.
However, this no longer holds on a torus.
Let us consider a flat two-dimensional torus with constant $D^{\mu\nu}$ and an instantaneously uniform density, and let $v$ be a nonzero constant velocity along a periodic direction.
This velocity does not change the density, so it belongs entirely to the housekeeping part.
Nevertheless, it is not rotational, because the derivatives of a globally defined vector potential have vanishing spatial average on the torus, whereas a constant velocity does not.
The housekeeping part can therefore contain a flow that is not rotational.

The weighted Hodge decomposition~\cite{Witten1982-cy, Warner_book_1983, Bueler1999-zc} identifies this additional flow on a closed manifold.
For any positive weight $\rho_t$, the theorem states that every velocity field is uniquely decomposed into three parts, which we call a gradient field, rotational field, and topological field.
These three fields are mutually orthogonal under the $\rho_t$-weighted inner product~\eqref{eq:inner_product}.
For the mean local velocity $v$, the gradient field is the excess velocity in Eq.~\eqref{eq:MN_decomposition}, and the other two fields therefore make up the housekeeping velocity:
\begin{equation}
    v_{\mathrm{hk}}^\mu = v_{\mathrm{rot}}^\mu + v_{\mathrm{topo}}^\mu,\quad
    v_{\mathrm{rot}}^\mu = \frac{1}{\rho_t}\nabla_\nu(\beta^{\mu\nu}\rho_t),
    \label{eq:closed_topological_decomposition_v}
\end{equation}
where $\beta^{\mu\nu}=-\beta^{\nu\mu}$ is an antisymmetric tensor field.
The rotational velocity $v_{\mathrm{rot}}$ generalizes the curl form above, and the antisymmetry of $\beta^{\mu\nu}$ ensures that it leaves the state unchanged.
The topological velocity $v_{\mathrm{topo}}$ is characterized by the two conditions
\begin{equation}
    \nabla_\mu(v_{\mathrm{topo}}^\mu\rho_t)=0,\quad
    \partial_\mu(v_{\mathrm{topo}})_\nu - \partial_\nu(v_{\mathrm{topo}})_\mu = 0,
    \label{eq:weighted_harmonic_conditions}
\end{equation}
with $(v_{\mathrm{topo}})_\mu \coloneq (D^{-1})_{\mu\nu} v_{\mathrm{topo}}^\nu$.
The first condition means that $v_{\mathrm{topo}}$ leaves the state unchanged, and the second means that it is curl-free.
The constant velocity in the example above satisfies both conditions and is therefore purely topological.

Since $v_{\mathrm{ex}}$, $v_{\mathrm{rot}}$, and $v_{\mathrm{topo}}$ are mutually orthogonal under the $\rho_t$-weighted inner product~\eqref{eq:inner_product}, we arrive at the topological decomposition of the EPR:
\begin{equation}
    \sigma = \sigma_{\mathrm{ex}} + \sigma_{\mathrm{rot}} + \sigma_{\mathrm{topo}},
    \label{eq:closed_topological_EPR_decomposition}
\end{equation}
with $\sigma_{\mathrm{rot}}\coloneq\|v_{\mathrm{rot}}\|_{\rho_t}^2$ and $\sigma_{\mathrm{topo}}\coloneq\|v_{\mathrm{topo}}\|_{\rho_t}^2$.
All three terms are nonnegative, and the last two sum to the housekeeping EPR, $\sigma_{\mathrm{hk}} = \sigma_{\mathrm{rot}} + \sigma_{\mathrm{topo}}$.
Equation~\eqref{eq:closed_topological_EPR_decomposition} holds for any instantaneous state during transient evolution as well as for the steady state.

References~\cite{Qian1999-se,O-Byrne2024-cf} identified topological contributions to the EPR for the steady state on compact Riemannian manifolds using the unweighted Hodge decomposition.
Our topological decomposition does not reduce to theirs even in steady states,
and thus offers a different approach to topological decompositions.
Because we use the weighted Hodge decomposition with the inner product~\eqref{eq:inner_product},
the three velocity components are mutually orthogonal,
and the EPR splits into three nonnegative contributions.
Moreover, the decomposition applies to nonstationary states as well as to the steady state.
The decomposition in Refs.~\cite{Qian1999-se,O-Byrne2024-cf} lacks these properties, and, in particular, the individual contributions can be negative.
We also note that Ref.~\cite{Nakazato2021-lj} decomposed the EPR using the Helmholtz decomposition in three-dimensional (topologically trivial) Euclidean space,
while the authors briefly envisioned the non-Euclidean Helmholtz--Hodge decomposition (that is, the Hodge decomposition).
In the present work, we have explicitly identified the topological part of the EPR, by pointing out that the weighted Hodge decomposition, rather than the ordinary one, is necessary.

To understand what distinguishes the rotational and topological parts, we examine the circulation $\oint_C w_\mu\, \dd x^\mu$ of a velocity field $w$ along a closed loop $C$, where $w_\mu \coloneq (D^{-1})_{\mu\nu} w^\nu$.
For a gradient field, $w_\mu = \partial_\mu\alpha$, the integral vanishes along every closed loop, so the excess velocity has no circulation.
In contrast, both $v_{\mathrm{rot}}$ and $v_{\mathrm{topo}}$ can have nonzero circulation along a closed loop.
To distinguish them, we consider an infinitesimal rectangular loop with sides $\varepsilon$ and $\eta$ along the $x^\nu$ and $x^\lambda$ directions.
The circulation along this loop is $\oint_C w_{\mu}\, \dd x^{\mu} = \varepsilon\eta(\partial_\nu w_\lambda - \partial_\lambda w_\nu) + o(\varepsilon\eta)$, and we call $\partial_\nu w_\lambda - \partial_\lambda w_\nu$ the local circulation.
The excess velocity has no local circulation, and neither does the topological velocity, by the second condition in Eq.~\eqref{eq:weighted_harmonic_conditions}.
Hence, any local circulation of $v$ comes from $v_{\mathrm{rot}}$.
Indeed, one can show that $\sigma_{\mathrm{rot}} = 0$ if and only if $v$ has no local circulation anywhere in $M$ (see End Matter).
Moreover, the circulation of $v$ along a contractible loop comes entirely from $v_{\mathrm{rot}}$,
since any contractible loop can be constructed as a sum of infinitesimal loops.
A nonzero $v_{\mathrm{topo}}$, by contrast, has nonzero circulation along some noncontractible loop,
as otherwise it would be a gradient field and thus orthogonal to $V_{\rho_t}$.

We remark on the relation to the first de Rham cohomology, which classifies curl-free fields modulo gradient fields~\cite{Witten1982-cy, Warner_book_1983, Bueler1999-zc}.
By the weighted Hodge decomposition, each cohomology class contains exactly one topological field.
The number of independent topological velocities equals the first Betti number, $b_1(M)$.
We note, however, that the value of $\sigma_{\mathrm{topo}}$ is not itself a topological invariant.
Topology fixes the number of independent directions, while $\rho_t$, $D^{\mu\nu}$, and $K^{\mu\nu} F_{\nu}$ determine the dissipation along them.

\textit{Example.---}
As an example, we decompose the mean local velocity on a two-dimensional flat torus $M$, which is made by identifying opposite edges of a rectangle with side lengths $L_1$ and $L_2$.
Such a torus is the configuration space of, e.g., a two-dimensional system with periodic boundary conditions or a pair of coupled rotary motors such as F$_\mathrm{o}$F$_1$-ATP synthase~\cite{Lathouwers2020-qp}.

We assume a constant and diagonal diffusion tensor, $D = \operatorname{diag}(D_1, D_2)$.
The metric is then given by $D^{-1} = \operatorname{diag}(D_1^{-1}, D_2^{-1})$,
and the associated volume element is $\mathrm{dvol}_{D^{-1}} = (D_1 D_2)^{-1/2} \, \dd x^1\, \dd x^2$.
We consider the initially uniform state, $\rho_0 = \sqrt{D_1 D_2}/(L_1 L_2)$, and the time-independent drift $(KF)^{\mu} \coloneq K^{\mu\nu}F_\nu$.
By the Hodge decomposition without weight, any such drift on the torus can be written as
\begin{equation}
    \begin{aligned}
        (K F)^1 &= D_1 \partial_1 \phi + \partial_2 \psi + w^1,\\
        (K F)^2 &= D_2 \partial_2 \phi - \partial_1 \psi + w^2,
    \end{aligned}
    \label{eq:torus_drift}
\end{equation}
where
$\phi$ and $\psi$ are scalar functions on $M$, and $w^1$ and $w^2$ are constants.
The first term is a gradient field, the second is a divergence-free flow with stream function $\psi$, and the third is a uniform flow.
At $t = 0$, the diffusion term in Eq.~\eqref{eq:Fokker--Planck} vanishes and $v = KF$ since $\rho_0$ is uniform,
and the three terms are exactly $v_{\mathrm{ex}}$, $v_{\mathrm{rot}}$, and $v_{\mathrm{topo}}$, respectively, with $\alpha = \phi$ and $\beta^{12} = \psi$ in Eqs.~\eqref{eq:MN_decomposition} and \eqref{eq:closed_topological_decomposition_v}.
In particular, $\sigma_{\mathrm{topo}} = (w^1)^2/D_1 + (w^2)^2/D_2$ at $t = 0$.
See the accompanying paper~\cite{accompanying_paper} for details, including a systematic decomposition of the mean local velocity for the uniform state.

\begin{figure}[t]
    \centering
    \includegraphics[width = 0.8\linewidth]{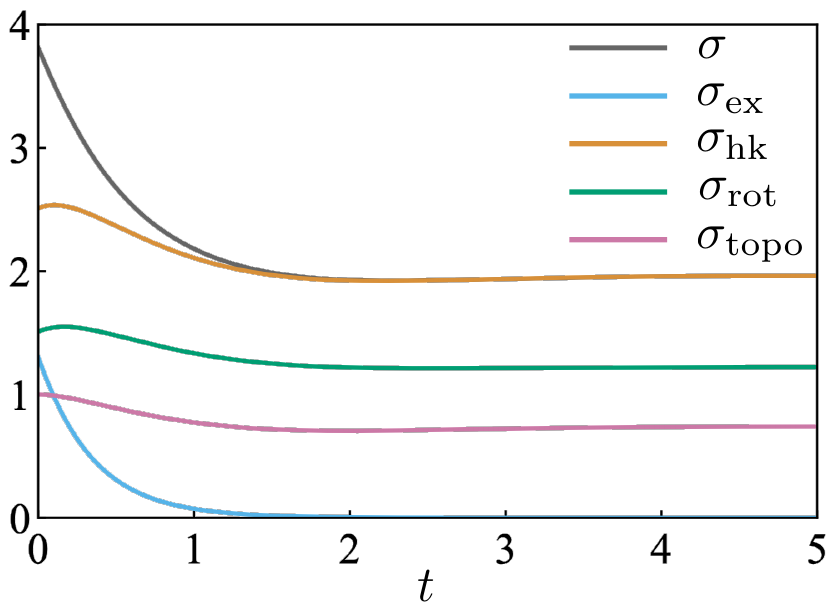}
    \caption{Time evolution of the EPR $\sigma$ (gray) and its components $\sigma_{\mathrm{ex}}$ (blue), $\sigma_{\mathrm{hk}}$ (orange), $\sigma_{\mathrm{rot}}$ (green), and $\sigma_{\mathrm{topo}}$ (purple) on the flat torus.
    The drift is given by Eq.~\eqref{eq:torus_drift} with $\phi = \sin(2\pi x^1/L_1) + \cos(2\pi x^2/L_2)$, $\psi = 0.5[\cos(2\pi x^1/L_1) + \cos(2\pi x^2/L_2)] + 0.2\cos(2\pi x^1/L_1 + 2\pi x^2/L_2) + 0.8\cos(2\pi x^1/L_1 - 2\pi x^2/L_2)$, and $(w^1, w^2) = (1, 0)$.
    The other parameters are $L_1 = 2\pi$, $L_2 = \sqrt{2}\pi$, $D_1 = 1.0$, and $D_2 = 0.8$.}
    \label{fig:EPR_Torus}
\end{figure}

For $t > 0$, the density $\rho_t$ becomes nonuniform.
Since $b_1(M) = 2$, the topological velocities form a two-dimensional space.
We take as its basis the topological fields $h_1$ and $h_2$ with $(h_i)_\mu = \delta_{\mu i} /L_i + \partial_{\mu} \chi_i$ $(i = 1, 2)$.
Here, the functions $\chi_1$ and $\chi_2$ are determined by the first condition in Eq.~\eqref{eq:weighted_harmonic_conditions}.
This normalization gives $h_1$ ($h_2$) unit circulation along the cycle in the $x^1$ ($x^2$) direction and zero circulation along the other.
The topological velocity $v_{\mathrm{topo}}$ is the orthogonal projection of $v$ onto the space spanned by $D h_1$ and $D h_2$.

We numerically solve the Fokker--Planck equation~\eqref{eq:Fokker--Planck} with the drift~\eqref{eq:torus_drift} and decompose $v$ at each time (see the End Matter for details of the numerical calculations).
Figure~\ref{fig:EPR_Torus} shows the time evolution of the EPR and its components.
The excess EPR decays to zero as the system relaxes to the nonequilibrium steady state.
In contrast, the rotational and topological EPRs approach nonzero values and together make up the housekeeping EPR in the steady state.
Although $w$ is fixed, $\sigma_{\mathrm{topo}}$ changes from $1$ at $t = 0$ to about $0.74$ in the steady state.
This is because the topological velocities depend on $\rho_t$.
This illustrates that $\sigma_{\mathrm{topo}}$ is not a topological invariant.

\begin{figure}[t]
    \centering
    \includegraphics[width = \linewidth]{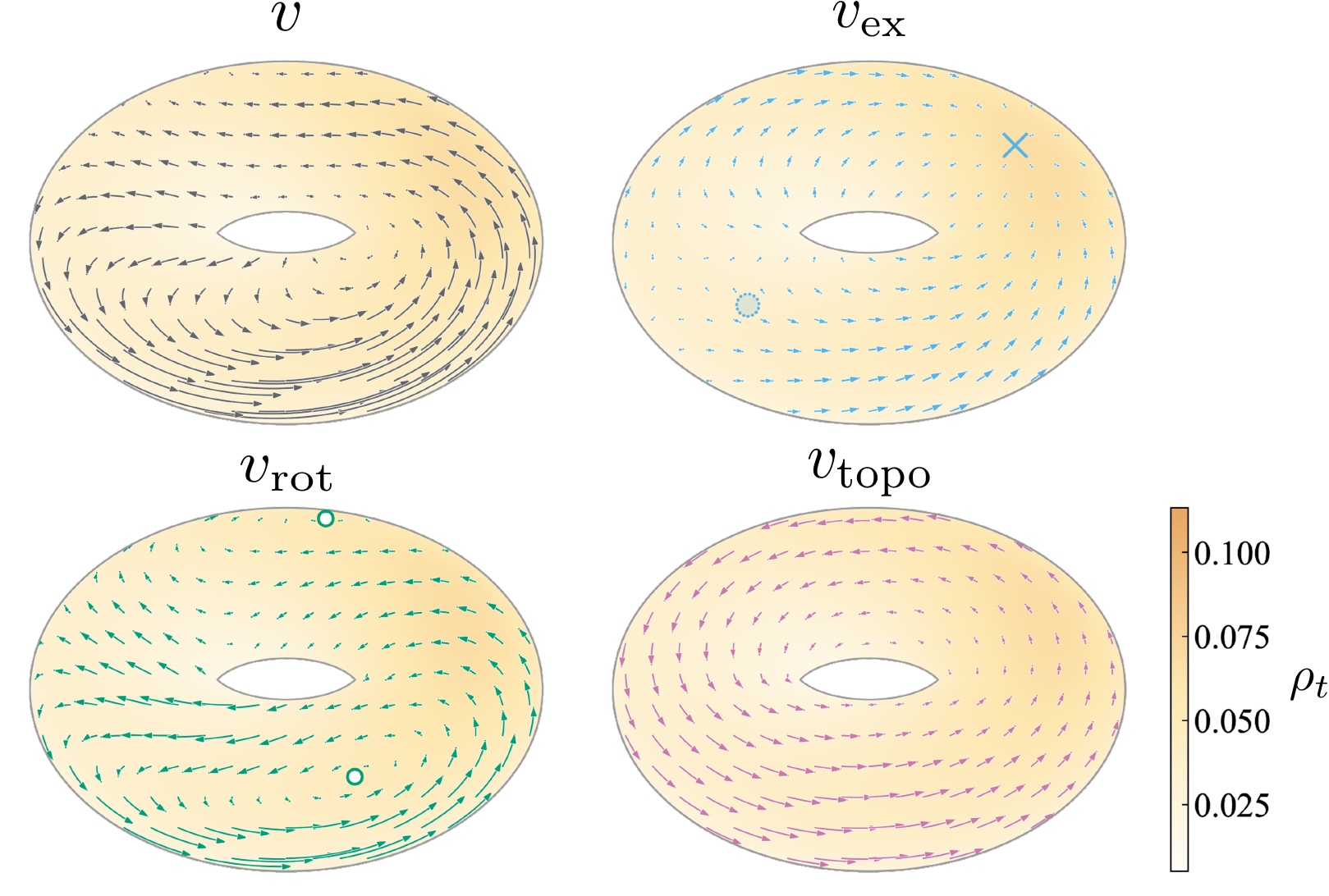}
    \caption{Probability density $\rho_t$ (color map) and velocity fields at $t = 0.4$: the mean local velocity $v$ (gray) and its excess (blue), rotational (green), and topological (purple) parts.
    For visualization, the flat torus is drawn as a torus embedded in three-dimensional space.
    The $x^1$ direction runs around the central hole.
    The blue dot and the blue cross mark the source and sink of $v_{\mathrm{ex}}$, respectively, and the green circles mark the centers of circulation of $v_{\mathrm{rot}}$.
    The parameters are the same as in Fig.~\ref{fig:EPR_Torus}.
    }
    \label{fig:Velocity_Torus}
\end{figure}

Figure~\ref{fig:Velocity_Torus} shows the state and the decomposed velocity fields at $t = 0.4$.
The excess velocity flows from a source to a sink and thereby drives the time evolution.
The rotational velocity circulates around its centers marked by green circles.
The topological velocity has no local circulation, yet it flows around the torus, mainly in the $x^1$ direction.
It is not uniform, since the first condition in Eq.~\eqref{eq:weighted_harmonic_conditions} involves $\rho_t$.

\textit{Projective TUR.---}
The topological decomposition also refines the thermodynamic uncertainty relation (TUR)~\cite{Barato2015-ub, Gingrich2016-zd, Horowitz2020-jz}, a tradeoff between the EPR and the relative variance of a current.
We consider the current associated with a covariant vector field $\zeta_\mu$ along a trajectory $x(s)$:
\begin{equation}
    J_{\zeta}[t_0, t] \coloneq \int_{t_0}^{t} \zeta_{\mu}(x(s), s) \circ \dd x^{\mu}(s),
\end{equation}
where $\circ$ denotes the Stratonovich product.
For overdamped Langevin systems, the short-time TUR reads~\cite{Otsubo2020-fb, Miller2025-hl}
\begin{equation}
    \frac{(j_{\zeta})^2}{\mathcal{D}_{\zeta}} \leq \sigma,
    \label{eq:short-time_TUR}
\end{equation}
where $j_{\zeta} \coloneq \lim_{\tau \to 0} \langle J_{\zeta}[t, t+\tau] \rangle / \tau = \langle D\zeta, v\rangle_{\rho_t}$ is the mean current, with $(D\zeta)^\mu \coloneq D^{\mu\nu}\zeta_\nu$.
The denominator $\mathcal{D}_{\zeta} \coloneq \lim_{\tau \to 0} \mathrm{Var}[J_{\zeta}[t, t+\tau]] /(2\tau) = \|D\zeta\|_{\rho_t}^2$ is the time-rescaled variance of the current.

The orthogonal decomposition refines this bound.
Substituting $v = v_{\mathrm{ex}} + v_{\mathrm{rot}} + v_{\mathrm{topo}}$ into $j_{\zeta} = \langle D\zeta, v\rangle_{\rho_t}$,
the mean current can be decomposed as $j_{\zeta} = j_{\zeta}^{\mathrm{ex}} + j_{\zeta}^{\mathrm{rot}} + j_{\zeta}^{\mathrm{topo}}$,
where $j_{\zeta}^{\alpha} \coloneq \langle D\zeta, v_{\alpha}\rangle_{\rho_t}$ for $\alpha \in \{\mathrm{ex}, \mathrm{rot}, \mathrm{topo}\}$.
Using the mutual orthogonality of $v_{\mathrm{ex}}$, $v_{\mathrm{rot}}$, and $v_{\mathrm{topo}}$, we can derive the projective TUR (see End Matter for the derivation):
\begin{equation}
    \frac{(j_{\zeta}^{\mathrm{ex}})^2}{\sigma_{\mathrm{ex}}} + \frac{(j_{\zeta}^{\mathrm{rot}})^2}{\sigma_{\mathrm{rot}}} + \frac{(j_{\zeta}^{\mathrm{topo}})^2}{\sigma_{\mathrm{topo}}} \leq \mathcal{D}_{\zeta},
    \label{eq:projective_TUR}
\end{equation}
where terms with $\sigma_{\alpha}=0$ should be understood to vanish, because then $v_{\alpha}=0$ and $j_{\zeta}^{\alpha}=0$.
Each term gives a lower bound on the corresponding EPR, $\sigma_{\alpha} \geq (j_{\zeta}^{\alpha})^2/\mathcal{D}_{\zeta}$.
While the bound for the excess EPR and its counterpart for the housekeeping EPR were derived in Ref.~\cite{Dechant2022-al},
the bounds for the rotational and topological EPRs are new.
By the Cauchy--Schwarz inequality, Eq.~\eqref{eq:projective_TUR} also implies the short-time TUR~\eqref{eq:short-time_TUR} and is thus tighter.
Note that reference~\cite{Kamijima2023-ty} derived the projective TUR for the excess and housekeeping parts of the Hatano--Sasa decomposition.
Equation~\eqref{eq:projective_TUR} is its threefold counterpart for our decomposition on Riemannian manifolds.

In the steady state, the topological term in Eq.~\eqref{eq:projective_TUR} can be isolated by a suitable choice of $\zeta_\mu$.
Let $\zeta_\mu$ be a time-independent and curl-free covariant vector field so that the rotational term vanishes.
Indeed, integration by parts gives $j_{\zeta}^{\mathrm{rot}} = -\int_M \beta^{\mu\nu}\rho_t \nabla_\nu\zeta_\mu\, \mathrm{dvol}_{D^{-1}}$.
This integral is zero because $\beta^{\mu\nu}$ is antisymmetric, whereas $\nabla_\nu\zeta_\mu$ is symmetric by $\partial_\nu\zeta_\mu - \partial_\mu\zeta_\nu = \nabla_\nu \zeta_\mu - \nabla_\mu \zeta_\nu = 0$.
Since $v_{\mathrm{ex}} = 0$ in the steady state, the excess term also vanishes.
Hence $j_{\zeta} = j_{\zeta}^{\mathrm{topo}}$, and Eq.~\eqref{eq:projective_TUR} reduces to
\begin{equation}
    \frac{(j_{\zeta})^2}{\mathcal{D}_{\zeta}} \leq \sigma_{\mathrm{topo}}.
    \label{eq:topological_TUR}
\end{equation}
The left-hand side can be estimated from trajectory data alone, without knowledge of $\rho_t$ or $v$.
The equality is attained for $\zeta_\mu = (v_{\mathrm{topo}})_\mu$, implying that $\sigma_{\mathrm{topo}}$ is the maximum of the left-hand side over curl-free $\zeta_\mu$.
For example, on the torus above, $\zeta_\mu\, \dd x^\mu = \dd x/L_1$ gives $J_{\zeta}[t_0, t] = \Delta x^1/L_1$, where $\Delta x^1$ is the displacement in the $x^1$ direction accumulated over $[t_0, t]$.
If $x^1$ is the rotation angle of a rotary motor, $J_{\zeta}$ equals the accumulated angle divided by $L_1 = 2\pi$.
In this example, Eq.~\eqref{eq:topological_TUR} reads $\sigma_{\mathrm{topo}} \geq \langle \dot{x}^1 \rangle^2/D_1$,
where $\langle \dot{x}^1 \rangle$ is the mean velocity in the $x^1$ direction.
The short-time TUR has been used to estimate the EPR~\cite{Manikandan2020-sk, Van-Vu2020-yn, Otsubo2020-fb, Otsubo2022-yv, Das2026-ff}, and the projective TUR to estimate its excess and housekeeping parts~\cite{Kamijima2023-ty}.
Equation~\eqref{eq:topological_TUR} extends this approach to the topological part.

\textit{Conclusion.---}
We have shown that, for overdamped Langevin systems on closed Riemannian manifolds, the EPR can be decomposed into excess, rotational, and topological parts.
The decomposition holds at every instant, for nonstationary states as well as for the steady state.
The decomposition rests on the weighted Hodge decomposition, which splits the mean local velocity uniquely into three mutually orthogonal parts.
The topological part has no local circulation but has nonzero circulation along some noncontractible cycle.
The number of its independent components equals the first Betti number $b_1(M)$.
The decomposition also refines the TUR into a projective TUR, which bounds each part of the EPR from below.
In the steady state, currents associated with curl-free fields give a lower bound on the topological EPR that can be estimated from trajectory data alone.
Since this bound is attainable, it can be used to estimate the topological EPR from experimental data.
We expect the topological decomposition to be useful for quantifying the dissipation of systems with nontrivial topology, such as rotary motors~\cite{Lathouwers2020-qp}.

\textit{Acknowledgments.---}
We thank Isaac Layton for valuable discussions.
This work was supported by JST ERATO Grant No. JPMJER2302, Japan, and in part with funding from Google.org.
K.T. and R.N. were supported by the World-leading Innovative Graduate Study Program for Materials Research, Information, and Technology (MERIT-WINGS) of the University of Tokyo.
R.N. was supported by JSPS KAKENHI Grant No. JP26KJ0820.
S.A. was supported by the Toyota Riken Overseas Fellowship.
S.S. was supported by JSPS KAKENHI Grant No. JP26K17047.
T.S. was supported by JST CREST Grant No. JPMJCR20C1 and by the Institute for AI and Beyond of the University of Tokyo.

\textit{AI Use Disclosure.---}
We used OpenAI's ChatGPT (GPT-5.5 Pro and GPT-5.6 Sol) to assist with the mathematical derivations and ChatGPT (GPT-5.6 Sol and GPT-6 Astra) to assist with the development of the numerical code.
We also used ChatGPT (GPT-6 Astra, GPT-6.2 Astra, and GPT-6.3 Astra) and Anthropic's Claude (Opus 5.5 and Fable 5.2) to assist with the writing of the manuscript.
We directed the use of the AI tool, independently verified the mathematical derivations, reviewed and tested the generated code, and reviewed the manuscript.
We take full responsibility for the content and results presented in this work.

\textit{Data Availability.---}
The numerical code used to produce the results in Figs.~\ref{fig:EPR_Torus} and \ref{fig:Velocity_Torus} is available at~\cite{github}.

\bibliography{ref}

\clearpage
\section*{End Matter}
\textit{Gradient form of the excess velocity.---}
We show that a velocity field belongs to $V_{\rho_t}$ if and only if it is orthogonal to all gradient fields.
This implies that the excess velocity is a gradient field.
For any velocity field $u$ and any smooth function $\phi$ on $M$, integration by parts gives
\begin{equation}
    \begin{split}
        \langle D\nabla \phi, u\rangle_{\rho_t}
        &= \int_M (D^{\mu\lambda}\nabla_\lambda\phi)(D^{-1})_{\mu\nu} u^\nu \rho_t\, \mathrm{dvol}_{D^{-1}}\\
        &= -\int_M \phi\, \nabla_\nu(u^\nu \rho_t)\, \mathrm{dvol}_{D^{-1}},
    \end{split}
    \label{eq:integration_by_parts_gradient}
\end{equation}
where $(D\nabla\phi)^\mu \coloneq D^{\mu\nu}\nabla_\nu\phi = D^{\mu \nu} \partial_\nu\phi$.
No boundary term appears because $M$ is closed.
If $u \in V_{\rho_t}$, the right-hand side vanishes for every $\phi$.
Conversely, if the left-hand side vanishes for every $\phi$, the choice $\phi = \nabla_\nu(u^\nu\rho_t)$ gives $\int_M [\nabla_\nu(u^\nu\rho_t)]^2\, \mathrm{dvol}_{D^{-1}} = 0$, and hence $u \in V_{\rho_t}$.

Since $v_{\mathrm{hk}}$ is the orthogonal projection of $v$ onto $V_{\rho_t}$, the excess velocity $v_{\mathrm{ex}} = v-v_{\mathrm{hk}}$ is orthogonal to $V_{\rho_t}$.
Hence, it has the gradient form $v_{\mathrm{ex}}^{\mu} =D^{\mu \nu} \partial_{\nu} \alpha$ for some potential function $\alpha$, yielding Eq.~\eqref{eq:MN_decomposition}.
In the steady state, Eq.~\eqref{eq:Fokker--Planck} gives $v\in V_{\rho_t}$, so $v_{\mathrm{ex}}=0$.

\textit{Local circulation and the rotational EPR.---}
Here, we show that $\sigma_{\mathrm{rot}} = 0$ if and only if the mean local velocity $v$ has no local circulation anywhere in $M$.
This shows that the nonzero rotational EPR is a signature of local circulation.
Using Eq.~\eqref{eq:closed_topological_decomposition_v} and integrating by parts, we obtain
\begin{equation}
    \begin{split}
        \sigma_{\mathrm{rot}} &= \int_M (v_{\mathrm{rot}})_{\mu} \nabla_{\nu} (\beta^{\mu \nu} \rho_t)\, \mathrm{dvol}_{D^{-1}}\\
        &= - \int_M \nabla_{\nu} (v_{\mathrm{rot}})_{\mu}\, \beta^{\mu \nu} \rho_t\, \mathrm{dvol}_{D^{-1}}\\
        &= \frac{1}{2} \int_M [\partial_{\mu} (v_{\mathrm{rot}})_{\nu} - \partial_{\nu} (v_{\mathrm{rot}})_{\mu}]\, \beta^{\mu \nu} \rho_t\, \mathrm{dvol}_{D^{-1}},
    \end{split}
    \label{eq:rotational_EPR}
\end{equation}
where $(v_{\mathrm{rot}})_{\mu} = (D^{-1})_{\mu\nu} v_{\mathrm{rot}}^\nu$.
In the last line, we used the antisymmetry of $\beta^{\mu\nu}$ and $\nabla_\mu u_\nu - \nabla_\nu u_\mu = \partial_\mu u_\nu - \partial_\nu u_\mu$, which follows from the symmetry of the Christoffel symbols, $\Gamma^\lambda_{\mu\nu} = \Gamma^\lambda_{\nu\mu}$.
Since $v_{\mathrm{ex}}$ and $v_{\mathrm{topo}}$ have no local circulation, $\partial_\mu v_\nu - \partial_\nu v_\mu = \partial_\mu (v_{\mathrm{rot}})_\nu - \partial_\nu (v_{\mathrm{rot}})_\mu$ holds.
If $v$ has no local circulation, Eq.~\eqref{eq:rotational_EPR} thus gives $\sigma_{\mathrm{rot}} = 0$.
Conversely, if $\sigma_{\mathrm{rot}} = 0$, then $v_{\mathrm{rot}} = 0$, and hence $v$ has no local circulation.

\textit{Derivation of the projective TUR.---}
Here, we derive the projective TUR~\eqref{eq:projective_TUR}.
This inequality follows from the nonnegativity of the squared norm of the residual vector:
\begin{align}
    \begin{split}
        0 &\leq \left\|D \zeta - \sum_{\alpha \colon \sigma_{\alpha} \neq 0} \frac{j_{\zeta}^\alpha}{\sigma_{\alpha}} v_{\alpha}\right\|^2_{\rho_t}\\
          &= \|D \zeta\|^2_{\rho_t} - 2 \sum_{\alpha \colon \sigma_{\alpha} \neq 0} \frac{j_{\zeta}^\alpha}{\sigma_{\alpha}} \langle D \zeta, v_{\alpha}\rangle_{\rho_t}\\
          &\phantom{=} + \sum_{\alpha \colon \sigma_{\alpha} \neq 0} \frac{(j_{\zeta}^\alpha)^2}{(\sigma_{\alpha})^2} \|v_{\alpha}\|^2_{\rho_t}\\
          &= \mathcal{D}_{\zeta} - \sum_{\alpha \colon \sigma_{\alpha} \neq 0} \frac{(j_{\zeta}^\alpha)^2}{\sigma_{\alpha}},
    \end{split}
    \label{eq:derivation_projective_TUR}
\end{align}
where we used the mutual orthogonality of $v_{\mathrm{ex}}$, $v_{\mathrm{rot}}$, and $v_{\mathrm{topo}}$.
Rearranging Eq.~\eqref{eq:derivation_projective_TUR} gives Eq.~\eqref{eq:projective_TUR}.

\textit{Details of the numerical calculation.---}
To obtain the results in Figs.~\ref{fig:EPR_Torus} and \ref{fig:Velocity_Torus},
we discretized the Fokker--Planck equation~\eqref{eq:Fokker--Planck} with the drift in Eq.~\eqref{eq:torus_drift} using the Fourier collocation method on a periodic grid of $65\times65$ points.
Denoting the resulting linear generator by $\mathcal{L}$,
we computed $\rho_t$ in Fourier space as $\hat{\rho}_t=e^{t\mathcal{L}}\hat{\rho}_0$ at 200 equally spaced times from $t=0$ to $t=5$.
We also computed the steady state independently by solving $\mathcal{L}\hat{\rho}_{\mathrm{ss}}=0$.

At each of these times, we decomposed the mean local velocity.
For the excess velocity, $v_{\mathrm{ex}}^{\mu} = D^{\mu \nu} \partial_\nu \alpha$, we solved the weighted Poisson equation
\begin{equation}
    \nabla_{\mu} (D^{\mu \nu} (\partial_\nu \alpha) \rho_t) = \nabla_{\mu} (v^{\mu} \rho_t).
    \label{eq:excess_weighted_Poisson_equation}
\end{equation}
For the topological velocity, we determined the basis $(h_i)_{\mu} = \delta_{\mu i}/L_i + \partial_{\mu} \chi_i$ $(i = 1,2)$ by solving the weighted Poisson equations that express the first condition in Eq.~\eqref{eq:weighted_harmonic_conditions}:
\begin{equation}
    \nabla_{\mu} (D^{\mu \nu} (\delta_{\nu i}/L_i + \partial_\nu \chi_i) \rho_t) = 0.
    \label{eq:topological_weighted_Poisson_equation}
\end{equation}
We solved these equations by the conjugate gradient method with a relative tolerance of $2\times10^{-11}$.
Equation~\eqref{eq:excess_weighted_Poisson_equation} gave the potential $\alpha$, and hence $v_{\mathrm{ex}}$ and $v_{\mathrm{hk}} = v - v_{\mathrm{ex}}$.

We then obtained the topological velocity $v_{\mathrm{topo}}$ by projecting $v_{\mathrm{hk}}$ onto the span of $D h_1$ and $D h_2$.
To this end, we write $v_{\mathrm{topo}}^{\mu} = \sum_{j=1}^2 \mathcal{A}_j D^{\mu \nu} (h_j)_{\nu}$ and introduce the cycle current along the corresponding cycle as $\mathcal{J}^j \coloneq \langle D h_j, v_{\mathrm{hk}} \rangle_{\rho_t}$.
The cycle current, the cycle affinity, and the cycle decomposition of $\sigma_{\mathrm{topo}}$ are discussed in detail in the accompanying paper~\cite{accompanying_paper}.
The coefficients $\mathcal{A}_j$ are determined by the linear equations $\sum_{k=1}^2 G_{jk} \mathcal{A}_k = \mathcal{J}^j$, where $G_{jk} \coloneq \langle D h_j, D h_k \rangle_{\rho_t}$ is the Gram matrix.
Solving these equations gave $\mathcal{A}_j$, and thus $v_{\mathrm{topo}}$ and $v_{\mathrm{rot}}=v_{\mathrm{hk}}-v_{\mathrm{topo}}$.

We verified that the three velocity components are mutually orthogonal and Eq.~\eqref{eq:closed_topological_EPR_decomposition} holds to within $10^{-15}$ at all times.
To check convergence, we repeated the calculation at $t=0.4$ and in the steady state on grids of $33\times33$ and $49\times49$ points.
The total EPR and its three components agreed with those on the $65\times65$ grid to within $10^{-13}$.

\end{document}